\documentclass[aps,prb,preprint,10pt,notitlepage,nofootinbib,longbibliography]{revtex4-2}
\usepackage{amsmath,amssymb,graphicx}
\usepackage[hidelinks]{hyperref}
\usepackage[T1]{fontenc}
\usepackage{lmodern}
\usepackage{booktabs}
\usepackage{microtype}

\newcommand{\dd}{\mathrm{d}}
\newcommand{\Tzero}{T_{c0}}
\newcommand{\rhzero}{r_{h0}}
\newcommand{\K}{\mathcal{K}}

\newcommand{\Npair}{\mathcal{N}_P}

\newcommand{\Intk}{\int\!\frac{\dd^3 k}{(2\pi)^3}}

\hypersetup{pdftitle={Pairing response to screened charged disorder in a holographic superconductor},pdfauthor={Wen-Yu Wen}}
\begin{document}
\title{Pairing response to screened charged disorder in a holographic superconductor}
\author{Wen-Yu Wen}
\email{wenw@cycu.edu.tw}
\affiliation{Department of Physics and Center for High Energy Physics,\\
Chung Yuan Christian University, Taoyuan City, Taiwan}

\begin{abstract}
Charged impurities can suppress superconducting pairing even after mobile carriers screen their electric potential. The size of the effect depends on which wavelengths survive screening and how strongly they perturb the pairing instability. We separate these effects in a holographic model with three spatial dimensions, varying the carrier density $n$ while holding the impurity-free pairing temperature fixed. In the density-dominated regime, the weak-disorder reduction in the pairing temperature scales as $n^{-1/6}$ at long screening lengths. At shorter screening lengths, a broad impurity spectrum probes the pairing response at shorter wavelengths. The reduction then scales as $n^{-1/3}$ or $n^{-1/2}$ for pairing operators with scaling dimensions $3$ and $7/2$, respectively. A bound on the error of the Thomas--Fermi approximation shows that this crossover survives when the carrier response varies with wavelength. In finite boxes with random impurities, a variational calculation shows that the pairing mode can concentrate in a small fraction of the sample. A separate calculation with a periodic source finds that the paired state has lower free energy than the normal state at the temperatures sampled below onset.
\end{abstract}
\maketitle

\section{Introduction}\label{sec:intro}

Increasing the carrier density can shorten the range of the potential from charged impurities. Whether this raises the pairing onset, and by how much, also depends on which spatial wavelengths the pairing mode responds to. We isolate these two responses in a three-dimensional model with separate carrier and pairing sectors. Changing the normal-state carrier density $n$ changes the screening while holding the clean pairing onset $T_{c0}$ fixed. The phenomenological relation $T_c=T_U-Bn^{-1/6}$ proposed by Liu, Gao, and Shi~\cite{Liu} motivates us to ask when the onset deficit inherits the density dependence of the screening length.

The holographic model describes both responses in a single geometry. The onset occurs when the normal state becomes unstable to condensation of a charged bulk scalar, which represents the pairing order parameter~\cite{HHH,Brynjolfsson}. An imposed modulation of the pairing chemical potential changes the onset with wavevector~\cite{Flauger}. Hutasoit et al.\ showed that the response at large modulation wavevector depends on the dimension of the order parameter~\cite{Hutasoit}. A random chemical potential can enhance pairing locally~\cite{Arean} and, at stronger disorder, produce superconducting islands and a transition to a metal~\cite{AreanMetal}. Interactions between charged and neutral bulk scalars provide a different route by which one order can suppress another~\cite{Basu}. We use a neutral scalar sourced by the screened impurity potential. The neutral field raises the effective mass of the pairing scalar by an amount proportional to the square of its amplitude, which suppresses pairing. 

Disorder can also produce spatially inhomogeneous pairing in microscopic lattice calculations~\cite{GhosalInhomogeneous}. Our model isolates a definite pairing-mass channel. The assumed positive coupling changes the local tendency to pair, so Anderson's result for nonmagnetic elastic scattering in an isotropic $s$-wave superconductor~\cite{AndersonDirty} places no constraint on this channel.

Combining the screened impurity spectrum with the momentum-dependent pairing response, we obtain the leading fractional reduction in the pairing temperature,
\begin{equation}
 \delta\equiv\frac{\Tzero-T_c}{\Tzero}
 =\eta\gamma^2\Delta_i g^2
 \Intk \frac{\K(k/\rhzero)}{[k^2+g\chi_n(k)]^2}
 +O(\Delta_i^2).
 \label{eq:master}
\end{equation}
Here $T_c$ denotes the disorder-averaged onset of the mode connected to the clean homogeneous instability. We take the weak-disorder limit at fixed volume before passing to the continuum. The wave number is $k=|\mathbf{k}|$, $\rhzero$ is the clean critical horizon radius, and $\chi_n(k)$ is the static normal-state carrier susceptibility at $\Tzero$. The impurity spectral weight $\Delta_i$, Coulomb coupling $g$, source conversion factor $\gamma$, and mass coupling $\eta$ set the amplitude. The bulk dynamics determine the response kernel $\K$. At long screening lengths, $\K$ is nearly constant over the dominant momenta and the deficit inherits the density dependence of the screening length. At shorter screening lengths, changing the operator dimension from $3$ to $7/2$ changes the kernel's large-momentum tail from $1/k$ to $1/k^2$. We bound the error of the Thomas--Fermi approximation in both regimes. We then study spatial redistribution in finite three-dimensional random samples and solve a periodic benchmark with unrestricted radial dependence.

\section{Carrier screening in a Lifshitz bath}\label{sec:model}
\subsection{Lifshitz background and probe limit}\label{sec:fields}

We use a Lifshitz geometry~\cite{Kachru} with three boundary spatial dimensions and dynamical exponent \(z=2\), so time scales as length squared in the asymptotic geometry. We set the curvature radius to one. The finite-temperature metric and its temperature are
\begin{equation}
 \dd s^2=-r^4 f(r)\dd t^2+\frac{\dd r^2}{r^2 f(r)}+r^2\dd\mathbf{x}^2,
 \qquad
 f(r)=1-\left(\frac{r_h}{r}\right)^5,\qquad T=\frac{5r_h^2}{4\pi}.
 \label{eq:metric}
\end{equation}
For example, this geometry solves the Einstein--Maxwell--dilaton theory~\cite{Taylor}
\begin{equation}
 S_{\mathrm{bath}}=\frac{1}{2\kappa_g^2}\int\!\dd^5x\sqrt{-g}
 \left[R+20-\tfrac12(\partial\phi)^2-\tfrac14 e^{-\sqrt{6}\phi}H_{MN}H^{MN}\right].
 \label{eq:bath}
\end{equation}
The supporting fields are \(\phi=\sqrt{6}\ln r\) and \(H_{rt}=\sqrt{10}\,r^4\). A separate Dirac--Born--Infeld (DBI) field \(A\), with its field scale absorbed into \(F=\dd A\), carries the screening charge~\cite{HPST}. The pairing scalar \(\Psi\) couples to a Maxwell field \(C\) and to a massless real scalar \(X\). The probe actions are
\begin{align}
 S_A&=-\tau\int\!\dd^5x\left[\sqrt{-\det(g+F)}-\sqrt{-g}\right], \label{eq:dbi}\\
 S_P&=-\Npair\int\!\dd^5x\sqrt{-g}\left[
 \tfrac14 G^2+|D\Psi|^2+(m_\Psi^2+\eta X^2)|\Psi|^2
 +\tfrac{u_\Psi}{2}|\Psi|^4+\tfrac12(\partial X)^2\right],
 \label{eq:pair}
\end{align}
where $G=\dd C$, $D=\nabla-iq_PC$, $m_\Psi^2=-6$, $\eta>0$, and $u_\Psi\geq0$. The pairing scalar carries charge $q_P$ under $C$. In the clean theory the mass is above the stability bound $m^2\geq-25/4$. In standard quantization~\cite{AndradeRoss}, the pairing and neutral operators have scaling dimensions $\Delta_\Psi=3$ and $\Delta_X=5$, respectively. In Sec.~\ref{sec:pairing-dimension}, we vary $m_\Psi^2$ to examine how the pairing response depends on $\Delta_\Psi$. The normal-state pairing potential is $C_t=\mu_P(1-r_h/r)$, where $\mu_P$ is the pairing chemical potential. In single-gauge-field models the carrier density can also determine the clean transition temperature~\cite{Mohammadi}. Our two-sector construction allows us to vary the DBI carrier density $n$ at fixed $\mu_P$. This isolates the effect of screening on the superconducting onset. To neglect the backreaction of the carrier sector on the background geometry, we require $\kappa_g^2\tau\sqrt{1+n^2/(\tau^2r_h^6)}\ll1$, together with a negligible contribution from the pairing sector. The large-density limits considered below are taken within these conditions or after taking the probe limit.

\subsection{Thermodynamic and finite-momentum response}
\label{sec:carrier}

The conserved radial electric displacement gives the carrier density $n$ of the boundary theory. Writing $\mathcal L_A$ for the DBI Lagrangian density and $A_t'=\partial_r A_t$, we obtain
\begin{equation}
 n=\frac{\partial\mathcal{L}_A}{\partial A_t'}
 =\frac{\tau r^2 A_t'}{\sqrt{1-(A_t'/r)^2}}.
 \label{eq:carrier-density}
\end{equation}
Inverting this relation determines the radial electric field $A_t'$. The
chemical potential is then obtained by integrating the electric field from
the horizon to the boundary. Imposing the regularity condition $A_t(r_h)=0$,
we find
\begin{equation}
 \mu=r_*^2\int_{r_h/r_*}^{\infty}\frac{x\,dx}{\sqrt{1+x^6}},
 \label{eq:carrier-chemical-potential}
\end{equation}
where $r_*=(n/\tau)^{1/3}$ is the radial scale associated with the carrier
density. The ratio $r_*/r_h$ characterizes the competition between the density
and thermal scales.

The static density susceptibility measures the response of the carrier density to a small change in chemical potential. Differentiating Eq.~\eqref{eq:carrier-chemical-potential} at fixed temperature (and hence fixed $r_h$) and introducing $u=r_h/r$ and $b=n/(\tau r_h^3)$, we obtain
\begin{equation}
 \chi_n(0)\equiv\left(\frac{\partial n}{\partial\mu}\right)_T
 =\frac{\tau r_h}{\displaystyle\int_0^1(1+b^2u^6)^{-3/2}\,du}.
 \label{eq:static-susceptibility}
\end{equation}
In the density-dominated regime, $r_*\gg r_h$, the chemical potential and
density susceptibility admit the expansions
\begin{equation}
 \begin{aligned}
 \mu&=C_\mu r_*^2-\frac{r_h^2}{2}+\frac{r_h^8}{16r_*^6}
       +O(r_h^{14}/r_*^{12}),\\[3pt]
 \chi_n(0)&\simeq A_\chi\tau^{2/3}n^{1/3},
 \end{aligned}
 \label{eq:high-density-response}
\end{equation}
where
\[
 C_\mu=\frac{\Gamma(1/3)\Gamma(1/6)}{6\sqrt{\pi}},
 \qquad A_\chi=\frac{3}{2C_\mu}\simeq1.069761.
\]
The density dependence in Eq.~\eqref{eq:high-density-response} follows directly from Lifshitz scaling. In three spatial dimensions with dynamical exponent $z=2$, the chemical potential scales as $\mu\sim n^{2/3}$ in the density-dominated regime. This gives $\chi_n(0)\sim n^{1/3}$ without assuming free-electron behavior.

The DBI model gives both the numerical coefficient of the $n^{1/3}$ scaling and its crossover to a constant susceptibility, $\chi_n(0)\simeq\tau r_h$, at low density. A Maxwell action gives $\mu=n/(\tau r_h)$ and hence a density-independent susceptibility at all densities. The nonlinear DBI action is therefore essential for producing density-dependent screening in our model.

Spatially varying impurities probe the static susceptibility at finite momentum. For a related calculation in a charged black-hole background, see Ref.~\cite{Blake}. Here we perturb the normal-state DBI gauge potential,
\[
 A_t(u,\mathbf{x})=\bar A_t(u)+\zeta\,a_s(u)e^{i\mathbf{k}\cdot\mathbf{x}},
\]
where $\bar A_t$ is the homogeneous background, $\zeta$ is the perturbation amplitude, and $k=|\mathbf{k}|$ is the wave number. We define
\[
 s=\frac{k}{r_h},\qquad B_b=1+b^2u^6,\qquad f=1-u^5.
\]
Expanding Eq.~\eqref{eq:dbi} to quadratic order in the fluctuation gives the radial functional in Appendix~\ref{app:static-response}. Its linear equation and boundary conditions are
\begin{equation}
 \begin{gathered}
 (B_b^{3/2}a_s')'-s^2\frac{\sqrt{B_b}}{f}a_s=0,\\[3pt]
 a_s(0)=1,\qquad a_s(1)=0.
 \end{gathered}
 \label{eq:finite-momentum-susceptibility}
\end{equation}
The boundary values impose a unit chemical potential perturbation and regularity at the horizon. Primes now denote derivatives with respect to $u$. The induced boundary electric flux gives
\[
 \chi_n(k)=-\tau r_h a_s'(0).
\]
At zero momentum, the radial flux is conserved, and Eq.~\eqref{eq:finite-momentum-susceptibility} reproduces the thermodynamic susceptibility in Eq.~\eqref{eq:static-susceptibility}. In the opposite limit, $k\gg r_*,r_h$, the fluctuation is concentrated near the boundary, within a radial region $u\sim r_h/k$, and the susceptibility approaches $\chi_n(k)\sim\tau k$.

To describe the screening of charged impurities, we couple the holographic density response to three-dimensional boundary electrostatics. An impurity density fluctuation $\delta n_i$ generates a potential energy $U$, which induces a carrier-density response $\delta n=-\chi_n(k)U$. Solving $k^2 U(\mathbf{k})=g[\delta n_i(\mathbf{k})+\delta n(\mathbf{k})]$ gives
\begin{equation}
 U(\mathbf{k})=\frac{g\,\delta n_i(\mathbf{k})}{k^2+g\chi_n(k)},
 \label{eq:screened-potential}
\end{equation}
where $g=e^2/\epsilon_{\rm b}$ and $\epsilon_{\rm b}$ is the
background permittivity. In the long-wavelength limit, the Thomas--Fermi approximation amounts to
replacing $\chi_n(k)$ by its thermodynamic value $\chi_n(0)$. For a unit
point impurity, the inverse Fourier transform of
Eq.~\eqref{eq:screened-potential} then gives
\[
 U(\rho)=\frac{g}{4\pi\rho}e^{-\kappa\rho},
 \qquad \kappa^2=g\chi_n(0),
\]
where $\rho=|\mathbf{x}|$ denotes the distance from the impurity in the
boundary theory. Substituting the density susceptibility obtained in
Eq.~\eqref{eq:high-density-response}, we find, in the density-dominated
regime $r_*\gg r_h$,
\[
 \lambda_{\rm scr} = \kappa^{-1}\simeq
 \frac{n^{-1/6}}{\sqrt{gA_\chi\tau^{2/3}}}.
\]
The nonlinear DBI dynamics gives $\chi_n(0)\propto n^{1/3}$, which, through the electrostatic relation $\lambda_{\rm scr}\propto\chi_n(0)^{-1/2}$, leads to $\lambda_{\rm scr}\propto n^{-1/6}$. Thus, at fixed electromagnetic coupling and DBI normalization, increasing the carrier density shortens the range of the impurity potential.

Equation~\eqref{eq:screened-potential} incorporates the Coulomb interaction into the holographic density response~\cite{Blake,Mauri}. We calculate the irreducible susceptibility from the boundary electric flux in Eq.~\eqref{eq:finite-momentum-susceptibility}, before including the Coulomb interaction. A boundary contact term proportional to $k^2$ can be absorbed into a redefinition of $g$, with a corresponding adjustment of the external source normalization.

\section{Pairing onset at weak disorder}
\label{sec:weak-disorder-kernel}

We now examine how the screened impurity potential affects the superconducting instability. In our model, the neutral scalar $X$ suppresses pairing through the positive mass term $\eta X^2|\Psi|^2$ in Eq.~\eqref{eq:pair}. The screened potential first induces a neutral perturbation at the boundary, which then propagates into the bulk and modifies the effective mass of the pairing scalar.

Since we consider static impurities, the neutral field depends only on the holographic radial coordinate and the boundary spatial coordinates, $X=X(u,\mathbf{x})$, where $u=r_h/r$. We Fourier transform along the three boundary spatial directions,
\begin{equation*}
 X(u,\mathbf{x})=\int\frac{d^3k}{(2\pi)^3}\,e^{i\mathbf{k}\cdot\mathbf{x}}X(u,\mathbf{k}).
\end{equation*}
Here $X(u,\mathbf{k})$ denotes the radial profile of a spatial Fourier mode with wavevector $\mathbf{k}$, with $k=|\mathbf{k}|$. The radial coordinate is left untransformed. In particular, $X(0,\mathbf{k})$ is the boundary value of this mode.

We use the same Fourier convention for the screened potential $U(\mathbf{x})$ and the neutral boundary source $h(\mathbf{x})$. The coupling between the carrier and pairing sectors is specified by
\begin{equation}
 h(\mathbf{k})=\gamma U(\mathbf{k}),\qquad X(0,\mathbf{k})=h(\mathbf{k}).
 \label{eq:neutral-source-matching}
\end{equation}
The material parameter $\gamma$ converts the screened electrostatic potential energy into a neutral source. Such a coupling could arise from a local lattice distortion or a change in the charge state of a defect. Here we prescribe it as a constitutive relation and keep $\gamma$ fixed as the carrier density varies.
Together with $\eta>0$, this relation specifies the disorder channel through which the screened impurity potential competes with superconductivity.

To determine how disorder shifts the onset temperature, we first identify the superconducting mode in the absence of impurities. When $h=0$, the normal state has $X=0$, and the pairing scalar develops a static, homogeneous, source-free mode at the clean critical temperature $T_{c0}$. Introducing $\Psi(u)=u^3y(u)$, the linearized pairing equation takes the Sturm--Liouville form
\begin{equation}
 -(u^2fy')'+9u^5y=\ell^2W(u)y,\qquad W(u)=\frac{u^4(1-u)^2}{f(u)},
 \label{eq:clean-pairing-mode}
\end{equation}
where $\ell=\frac{q_P\mu_P}{r_h^2}$. The factor $u^3$ accounts for the source-free boundary behavior of the clean pairing scalar with scaling dimension $\Delta_\Psi=3$. The remaining function $y(u)$ is finite at the boundary and satisfies $y'(0)=0$, while regularity at the horizon requires $5y'(1)=-9y(1)$.

At fixed pairing chemical potential, lowering the temperature increases $\ell$. The first superconducting instability therefore occurs at the lowest eigenvalue of Eq.~\eqref{eq:clean-pairing-mode}. Normalizing the corresponding nodeless mode by $y_0(0)=1$, we obtain
\begin{equation*}
 \ell_0=9.766711,\qquad \frac{T_{c0}}{q_P\mu_P}=\frac{5}{4\pi\ell_0}=0.0407391.
\end{equation*}
We denote the horizon radius at the clean onset by $r_{h0}$, so that $T_{c0}=5r_{h0}^2/(4\pi)$. The radial profile $y_0(u)$ will serve as the reference mode for calculating the leading disorder correction.

\subsection{Propagation of the neutral perturbation}
We next determine how a spatially varying boundary source penetrates the holographic bulk. At the superconducting onset, the pairing scalar is infinitesimal, so the equation for $X$ can be solved in the normal state. Since this equation is linear and the background is translationally invariant, different spatial Fourier modes propagate independently. We may therefore write
\begin{equation*}
 X(u,\mathbf{k})=h(\mathbf{k})X_s(u),\qquad s=\frac{k}{r_{h0}}.
\end{equation*}
The function $X_s(u)$ describes the radial propagation of a unit boundary perturbation with dimensionless momentum $s$. Substituting the Fourier decomposition into the neutral scalar equation gives
\begin{equation}
 -\left(\frac{f}{u^4}X_s'\right)'+\frac{s^2}{u^4}X_s=0,\qquad X_s(0)=1,\qquad 5X_s'(1)=-s^2X_s(1).
 \label{eq:neutral-transfer}
\end{equation}
The first boundary condition fixes the normalization of the source, while the second ensures regularity at the black-brane horizon.

For a spatially uniform source ($s=0$), the solution is simply $X_0(u)=1$. At finite momentum, the additional positive term in Eq.~\eqref{eq:neutral-transfer} reduces the penetration of the neutral field into the bulk. Comparing solutions at two different momenta, we obtain
\begin{equation*}
 0<X_{s_2}(u)\leq X_{s_1}(u)\leq1,\qquad s_2\geq s_1\geq0.
\end{equation*}
This inequality follows from the maximum principle. The difference $X_{s_1}-X_{s_2}$ satisfies the differential equation at momentum $s_2$ with a nonnegative source $(s_2^2-s_1^2)X_{s_1}/u^4$, while the boundary and horizon conditions exclude negative values. Short-wavelength perturbations therefore penetrate less deeply into the bulk and have a smaller radial overlap with the pairing mode. They suppress pairing less efficiently than long-wavelength perturbations of the same boundary amplitude.

To connect the individual Fourier modes to a random distribution of charged impurities, we consider a centered, stationary impurity ensemble with a constant power spectrum over the relevant momenta. An overbar denotes the disorder average. Combining the screened potential in Eq.~\eqref{eq:screened-potential} with the source matching in Eq.~\eqref{eq:neutral-source-matching}, we obtain
\begin{equation}
\begin{aligned}
 \overline{\delta n_i(\mathbf{k})\delta n_i(\mathbf{k}')}
 &= (2\pi)^3\delta^{(3)}(\mathbf{k}+\mathbf{k}')\Delta_i,\\
 \overline{h(\mathbf{k})h(\mathbf{k}')}
 &= (2\pi)^3\delta^{(3)}(\mathbf{k}+\mathbf{k}')S_h(k),\\
 S_h(k)&=\frac{\gamma^2g^2\Delta_i}{[k^2+g\chi_n(k)]^2}.
\end{aligned}
\label{eq:disorder-spectrum}
\end{equation}
Here $S_h(k)$ measures the strength of the neutral boundary fluctuations at momentum $k$. The denominator is squared because the source spectrum contains two factors of the screened potential.

Although the neutral field has vanishing ensemble mean, its mean square is nonzero. Using the Fourier decomposition and Eq.~\eqref{eq:disorder-spectrum}, we find
\begin{equation*}
 \overline{X^2(u,\mathbf{x})}=\int\frac{d^3k}{(2\pi)^3}S_h(k)X_s^2(u).
\end{equation*}
After disorder averaging, the mean square depends only on the radial coordinate $u$. It therefore produces a spatially uniform but radially dependent positive mass correction to the pairing scalar, $\delta m_\Psi^2(u)=\eta\overline{X^2(u,\mathbf{x})}$.

\subsection{Projection onto the clean pairing mode}
For $\Delta_\Psi=3$, the impurity-induced mass correction enters the Sturm--Liouville equation as $\eta X^2y$. In a finite periodic volume, we calculate the leading eigenvalue shift using first-order perturbation theory in this mass term. Multiplying the perturbed equation by the clean pairing mode $y_0$, integrating over the radial coordinate, averaging over space and then over disorder, we obtain
\begin{equation*}
 \Delta(\ell^2)=\frac{\eta\int_0^1du\,y_0^2(u)\overline{X^2(u,\mathbf{x})}}{\int_0^1du\,W(u)y_0^2(u)}
 \quad\text{to leading order}.
\end{equation*}
The self-adjointness of the clean Sturm--Liouville operator ensures that the first-order correction to the eigenfunction does not contribute to the eigenvalue shift. We define two radial integrals,
\begin{equation}
 D=\int_0^1du\,W y_0^2,\qquad N(s)=\int_0^1du\,y_0^2X_s^2.
 \label{eq:radial-overlaps}
\end{equation}
The denominator $D$ is the weighted norm of the clean pairing mode, while $N(s)$ measures its overlap with a neutral perturbation of momentum $s$. Substituting the averaged mass correction into the eigenvalue shift yields
\begin{equation*}
 \Delta(\ell^2)=\frac{\eta}{D}\int\frac{d^3k}{(2\pi)^3}S_h(k)N(k/r_{h0})
 \quad\text{to leading order}.
\end{equation*}

Since the onset temperature is inversely proportional to $\ell$, a positive eigenvalue shift lowers $T_c$. The fractional reduction in the onset temperature is
\begin{equation*}
 \delta\equiv\frac{T_{c0}-T_c}{T_{c0}}=\frac{\Delta(\ell^2)}{2\ell_0^2}+O(\Delta_i^2).
\end{equation*}
The resulting momentum-dependent pairing kernel is
\begin{equation}
 \K(s)=\frac{N(s)}{2\ell_0^2D}.
 \label{eq:pairing-kernel}
\end{equation}
Our numerical calculation gives
\[ D=0.00663663,\qquad N(0)=0.696253,\qquad \K(0)=0.549911. \]
The kernel is independent of the normalization of $y_0$. It is positive and decreases with momentum because short-wavelength perturbations have a smaller radial overlap with the pairing mode.

Combining Eqs.~\eqref{eq:disorder-spectrum} and \eqref{eq:pairing-kernel}, we recover the leading onset deficit in Eq.~\eqref{eq:master},
\begin{equation*}
 \begin{aligned}
\delta&=\eta\int\frac{d^3k}{(2\pi)^3}S_h(k)\K(k/r_{h0})+O(\Delta_i^2)\\
 &=\eta\gamma^2\Delta_i g^2\int\frac{d^3k}{(2\pi)^3}
 \frac{\K(k/r_{h0})}{[k^2+g\chi_n(k)]^2}+O(\Delta_i^2).
\end{aligned}
\end{equation*}
This expression separates two physical effects. The screened impurity spectrum determines how much of the impurity potential remains at each momentum, while $\K(s)$ determines how efficiently the remaining potential suppresses pairing. Both quantities can be evaluated at the clean onset temperature $T_{c0}$, since the temperature shift affects the result only at higher order in disorder.

Our perturbative calculation follows the clean homogeneous pairing mode as disorder is gradually introduced in a finite periodic volume. We reduce the overall amplitude of a fixed disorder ensemble with finite fourth moment and take the weak-disorder limit before the infinite-volume limit of the leading-order coefficient. In an infinite random system, the first localized instability need not coincide with the onset of global superconducting coherence. Equation~\eqref{eq:master} describes the perturbative continuation of the clean homogeneous instability. We also neglect gravitational backreaction, which can modify the infrared geometry in the presence of marginal disorder~\cite{DisorderedHorizons}.

In the next section, we use the momentum dependence of the carrier susceptibility and the pairing kernel to determine how the reduction in $T_c$ scales with carrier density.

\section{Density dependence of the onset deficit}
\label{sec:density-dependence}

\subsection{Two screening regimes}
\label{sec:screening-regimes}

Equation~\eqref{eq:master} combines the screened impurity spectrum with the pairing kernel derived in Sec.~\ref{sec:weak-disorder-kernel}. We first use the Thomas--Fermi approximation, $\chi_n(k)\simeq\chi_n(0)$, while retaining the momentum dependence of $\K$. The accuracy of this approximation is addressed in Sec.~\ref{sec:finite-momentum-bound}.
Define $R(s)=\K(s)/\K(0)$, so that $R(0)=1$. Performing the angular integration in three spatial dimensions gives, to leading order in disorder,
\begin{equation}
\label{eq:tf-integral}
 \delta_{\rm TF}=\eta\gamma^2\Delta_i g^2\K(0)I_{\rm TF},
  \qquad
 I_{\rm TF}(\kappa)=\frac{1}{2\pi^2}\int_0^\infty
 \frac{k^2 R(k/r_{h0})}{(k^2+\kappa^2)^2}\,dk.
\end{equation}
Here $\kappa=\lambda_{\rm scr}^{-1}$ is the screening wave number. The ratio $\kappa/r_{h0}$ determines whether the impurity spectrum mainly probes the constant or the decreasing part of the pairing kernel.

\paragraph{Long screening length ($\kappa\ll r_{h0}$).}
In this regime, the dominant impurity momenta lie in the region where the pairing kernel is nearly constant. Rescaling $k=\kappa x$ in Eq.~\eqref{eq:tf-integral}, we obtain
\[
 I_{\rm TF}=\frac{1}{2\pi^2\kappa}\int_0^\infty
 \frac{x^2 R(\kappa x/r_{h0})}{(1+x^2)^2}\,dx
 \simeq \frac{1}{8\pi\kappa}.
\]
The reduction in the onset temperature is therefore proportional to the screening length~\cite{Skinner}. Using the density-dependent susceptibility derived in Eq.~\eqref{eq:high-density-response}, we find
\begin{equation}
\label{eq:long-screening-law}
 T_c\simeq T_{c0}-Bn^{-1/6},\qquad
 \frac{B}{T_{c0}}=\frac{\eta\gamma^2\Delta_i\K(0)g^{3/2}}
 {8\pi\sqrt{A_\chi}\,\tau^{1/3}}.
\end{equation}
This result reproduces the phenomenological inverse-sixth-root law and identifies $T_U$ with the clean onset temperature $T_{c0}$ within the scaling regime $r_*\gg r_{h0}\gg\kappa$. In terms of the dimensionless parameters $b_0=n/(\tau r_{h0}^3)$ and $\hat g=g\tau/r_{h0}$, these conditions become
\[
 1\ll b_0\ll(A_\chi\hat g)^{-3}.
\]
A wide scaling regime can therefore be obtained for sufficiently small $\hat g$, provided that the weak-disorder and probe approximations remain valid.

\paragraph{Short screening length ($\kappa\gg r_{h0}$).}
In this regime, the dominant impurity momenta probe the decreasing part of the pairing kernel if the spectrum is broad. To determine its large-momentum behavior, we take $s\gg1$ in Eq.~\eqref{eq:neutral-transfer} while keeping $x=su$ fixed. The neutral perturbation is then confined near the bulk boundary, $u\sim s^{-1}$, where $f\simeq1$ and $y_0\simeq1$. The normalized decaying solution gives
\begin{equation}
\label{eq:large-momentum-overlap}
 \begin{aligned}
 X_s(u)&\simeq (1+x+x^2/3)e^{-x},\\
 N(s)&\sim\frac{1}{s}\int_0^\infty (1+x+x^2/3)^2e^{-2x}\,dx
 =\frac{7}{4s}.
 \end{aligned}
\end{equation}
Thus $R(s)\sim c_\infty/s$, where $c_\infty=7/[4N(0)]=2.51346$. Substituting this form in Eq.~\eqref{eq:tf-integral} yields
\begin{equation}
\label{eq:short-screening-law}
 I_{\rm TF}(\kappa)\sim\frac{c_\infty r_{h0}}{4\pi^2\kappa^2},
 \qquad T_{c0}-T_c\propto n^{-1/3}
 \quad (r_{h0}\ll\kappa,\ r_*\gg r_{h0}).
\end{equation}
The stronger density dependence arises because short-wavelength impurity perturbations have a smaller radial overlap with the pairing mode. Both electrostatic screening and the decreasing pairing response therefore reduce the temperature deficit.

The $n^{-1/3}$ law requires the impurity spectrum to remain approximately flat up to momenta of order $\kappa$. If the spectrum has a fixed cutoff $\Lambda_i\ll\kappa$, the denominator in Eq.~\eqref{eq:tf-integral} is approximately $\kappa^4$ throughout the integration range. In this case, the temperature deficit scales as $n^{-2/3}$ for a fixed impurity spectrum and fixed couplings.

\begin{figure}[tbp]
 \centering
 \includegraphics[width=0.90\linewidth]{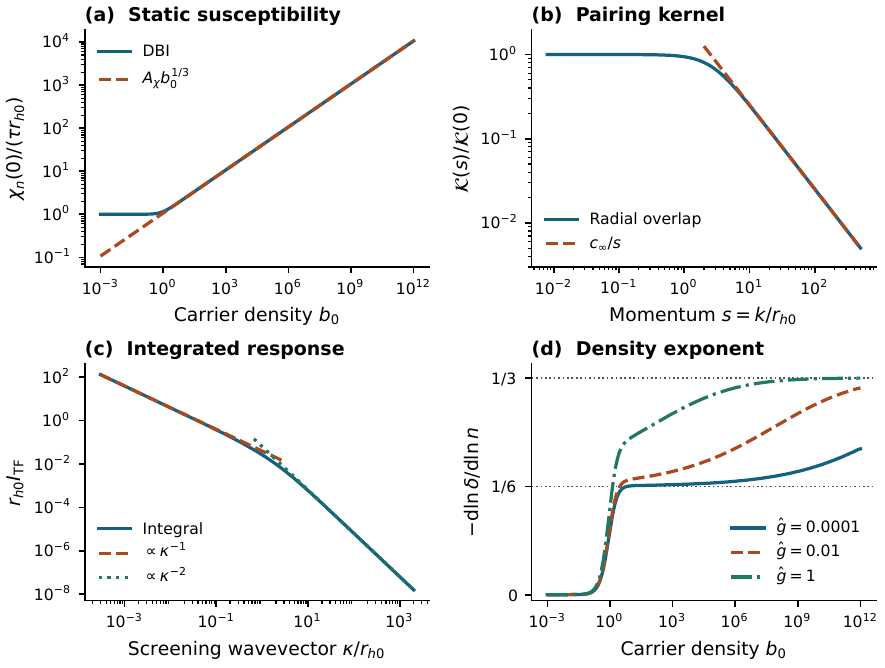}
 \caption{Density crossover for $\Delta_\Psi=3$. (a) Static carrier susceptibility and its high-density asymptote. (b) Normalized pairing kernel and its large-momentum limit. (c) Thomas--Fermi integral with the full pairing kernel. The reference slopes follow from Eqs.~\eqref{eq:long-screening-law} and \eqref{eq:short-screening-law}. (d) Effective exponent $-d\ln\delta/d\ln n$ for three fixed values of $\hat g$. The horizontal reference levels are $1/6$ and $1/3$. All panels use $r_{h0}=\tau=1$.}
 \label{fig:density-crossover}
\end{figure}

Figure~\ref{fig:density-crossover} illustrates the crossover between these regimes. The ratio of the full-kernel integral to its constant-kernel approximation, $8\pi\kappa I_{\rm TF}$, decreases from $0.9953$ to $0.9550$ and $0.6708$ as $\kappa/r_{h0}$ increases from $0.01$ to $0.1$ and $1$, respectively. The constant-kernel approximation therefore overestimates the suppression of superconductivity when the two momentum scales become comparable. At low carrier density, the susceptibility approaches a constant, as shown in Eq.~\eqref{eq:static-susceptibility}, and the effective density exponent approaches zero.

\subsection{A uniform bound on finite-momentum screening}
\label{sec:finite-momentum-bound}

The crossover above was obtained by retaining the full pairing kernel but neglecting the momentum dependence of the carrier susceptibility. We now isolate the error introduced by the latter approximation. Let $I_{\rm full}$ denote Eq.~\eqref{eq:tf-integral} with the denominator $(k^2+\kappa^2)^2$ replaced by $[k^2+g\chi_n(k)]^2$.

The static fluctuation equation~\eqref{eq:finite-momentum-susceptibility} admits a variational formulation. Appendix~\ref{app:static-response} shows that, at $r_h=r_{h0}$,
\begin{equation}
\label{eq:static-response-bound}
 0\leq\chi_n(k)-\chi_n(0)\leq\frac{\tau}{r_{h0}}J(b_0)k^2,
 \qquad J(b)=\int_0^1\frac{\sqrt{1+b^2u^6}}{1-u^5}a_0^2(u)\,du,
\end{equation}
where $a_0(u)$ is the unit-source carrier fluctuation at zero momentum. This estimate requires only the zero-momentum radial solution.

With $\varepsilon=\hat gJ(b_0)$, the full Coulomb denominator before squaring is bounded below by $k^2+\kappa^2$ and above by $(1+\varepsilon)(k^2+\kappa^2)$. Since the pairing kernel is positive, integration gives
\begin{equation}
\label{eq:tf-error-bound}
 (1+\varepsilon)^{-2}\leq\frac{I_{\rm full}}{I_{\rm TF}}\leq1,
 \qquad \varepsilon\sim0.318757\frac{g\tau}{r_*}
 \quad (r_*\gg r_{h0}).
\end{equation}
The bound holds uniformly in momentum and applies also in the presence of a fixed nonnegative impurity spectral weight common to both integrals. At fixed $g$ the relative error vanishes in the formal high-density probe limit. The short-screening continuum exponent therefore survives the full static DBI response.

\begin{table}[tbp]
 \centering
 \begin{tabular}{rrrrrr}
 \hline
 $b_0$ & $\hat g$ & $\kappa/r_{h0}$ & $r_{h0}I_{\rm TF}$ & Lower bound & $I_{\rm full}/I_{\rm TF}$\\
 \hline
 $10^3$ & 0.01 & 0.3271 & 0.10523 & 0.999363 & 0.99955\\
 $10^3$ & 1 & 3.2707 & 0.0044938 & 0.939172 & 0.96581\\
 $10^6$ & 0.01 & 1.0343 & 0.025508 & 0.999936 & 0.99996\\
 $10^6$ & 1 & 10.3429 & 0.00056232 & 0.993655 & 0.99670\\
 \hline
 \end{tabular}
 \caption{Comparison of the variational lower bound in Eq.~\eqref{eq:tf-error-bound} with numerical integration using the finite-momentum carrier response. The upper bound is unity in every case.}
 \label{tab:static-screening}
\end{table}

Table~\ref{tab:static-screening} confirms the estimate. At $\hat g=1$, increasing $b_0$ from $10^3$ to $10^6$ reduces the fractional correction $1-I_{\rm full}/I_{\rm TF}$ from $3.42\%$ to $0.33\%$, although $\kappa/r_{h0}$ increases from $3.27$ to $10.34$. The crossover in Fig.~\ref{fig:density-crossover} thus reflects the momentum dependence of the pairing kernel.

\subsection{Changing the dimension of the pairing operator}
\label{sec:pairing-dimension}

At large momentum, the neutral perturbation is confined near the bulk boundary. Its overlap with the pairing mode therefore depends on the near-boundary behavior of the pairing scalar. To examine this dependence, we vary the scalar mass while keeping the carrier sector and impurity couplings unchanged. In addition to $m_\Psi^2=-6$ ($\Delta_\Psi=3$), we consider $m_\Psi^2=-21/4$ ($\Delta_\Psi=7/2$) in standard quantization. The latter gives a clean eigenvalue $\ell_0=12.52974$. For each model, momenta are measured in units of its own clean critical horizon radius.

Writing $\Delta=\Delta_\Psi$ and $\Psi_0=u^\Delta y_\Delta$, with $y_\Delta(0)=1$, we find that the radial overlap for $\Delta=7/2$ contains an additional factor of $u$ compared with the case $\Delta=3$. This reduces the contribution from the near-boundary region and leads to a faster decrease of the pairing kernel at large momentum. Using Eq.~\eqref{eq:large-momentum-overlap}, we obtain
\begin{equation}
\label{eq:dimension-seven-halves}
 \begin{aligned}
 N_{7/2}(s)&=\int_0^1 u\,y_{7/2}^2X_s^2\,du
 \sim\frac{1}{s^2}\int_0^\infty x(1+x+x^2/3)^2e^{-2x}\,dx
 =\frac{25}{12s^2},\\
 I_{{\rm TF},7/2}(\kappa)&\sim\frac{25}{12N_{7/2}(0)}\frac{r_{h0}^2}{8\pi\kappa^3}.
 \end{aligned}
\end{equation}
In the density-dominated regime with $r_{h0}\ll\kappa\ll\Lambda_i$, the temperature deficit therefore scales as $n^{-1/2}$ for $\Delta=7/2$, compared with $n^{-1/3}$ for $\Delta=3$. At long screening lengths ($\kappa\ll r_{h0}$), both models recover the $n^{-1/6}$ law because their normalized pairing kernels approach unity at small momentum. The finite-momentum bound in Eq.~\eqref{eq:tf-error-bound} applies to both cases.

More generally, for $5/2<\Delta<4$, the large-momentum pairing kernel and the short-screening continuum deficit obey
\[
 \K_\Delta(s)\propto s^{-(2\Delta-5)},\qquad
 T_{c0}-T_c\propto n^{-(\Delta-2)/3}.
\]
Appendix~\ref{app:general-dimension} gives the derivation and discusses the role of the high-momentum cutoff.

\begin{figure}[tbp]
 \centering
 \includegraphics[width=0.90\linewidth]{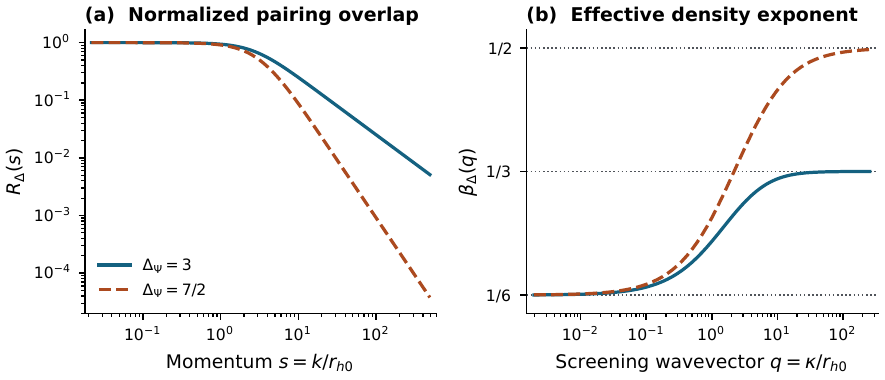}
 \caption{Pairing-dimension comparison. (a) Normalized overlaps $R_\Delta(s)=N_\Delta(s)/N_\Delta(0)$, with large-momentum powers $s^{-1}$ and $s^{-2}$ for $\Delta=3$ and $7/2$. (b) Effective density exponent from Eq.~\eqref{eq:finite-interval-exponent}. The reference levels are $1/6$, $1/3$ and $1/2$. Momenta are normalized to each scalar's own clean critical horizon radius.}
 \label{fig:pairing-dimension}
\end{figure}

Figure~\ref{fig:pairing-dimension}(a) confirms the predicted large-momentum behavior. The numerical ratio $N(128)/N(64)$ is $0.500005$ for $\Delta=3$ and $0.250011$ for $\Delta=7/2$, in agreement with the expected $1/s$ and $1/s^2$ behavior, respectively.

To test whether these different momentum dependences produce the predicted density laws, we define $q=\kappa/r_{h0}$. Since $q\propto n^{1/6}$ in the density-dominated regime, doubling $q$ increases the carrier density by a factor of $2^6$. We therefore define the effective density exponent over this interval as
\begin{equation}
\label{eq:finite-interval-exponent}
 \beta_\Delta(q)=\frac{\ln[I_{{\rm TF},\Delta}(qr_{h0})/I_{{\rm TF},\Delta}(2qr_{h0})]}{6\ln 2}.
\end{equation}
Between $q=256$ and $512$, the numerical integrals give $\beta_3=0.333$ and $\beta_{7/2}=0.498$, in agreement with the analytical predictions of $1/3$ and $1/2$. This comparison tests the asymptotic continuum integral in the probe limit.

\section{Pairing onset in three-dimensional random sources}
\label{sec:random-onset}

In the previous sections, we calculated the leading reduction in the onset temperature by averaging over impurity configurations. We now retain the spatial structure of individual configurations to examine how the pairing mode redistributes itself in response to disorder.

We generate a real Gaussian random impurity field with zero mean in a periodic cube of side $L$. Its power spectrum is proportional to $\exp(-k^2\xi_i^2)$ for $0<k\leq\Lambda_i$, where $\xi_i$ is the impurity correlation scale and $\Lambda_i$ is the momentum cutoff. Removing the zero mode ensures that the total impurity charge vanishes in each cube. With the full static susceptibility evaluated at $T_{c0}$, the spectrum of the screened source is
\[
 S_h^{\rm box}(k)=
 \frac{\gamma^2 g^2\Delta_i e^{-k^2\xi_i^2}}{[k^2+g\chi_n(k)]^2}
 \,\mathbf{1}_{0<k\leq\Lambda_i},\qquad
 \mathbf{k}\in(2\pi/L)\mathbb{Z}^3.
\]
We keep the resulting boundary source $h$ fixed during cooling. The leading shift then follows from Eq.~\eqref{eq:master} with this spectral weight and a discrete momentum sum. At finite disorder this prescription excludes additional temperature dependence from screening.

To focus on the spatial redistribution of the pairing mode, we choose $\Delta_\Psi=3$ and $\eta=1$. We adopt the variational ansatz
\[
 y(u,\mathbf{x})=y_0(u)\varphi(\mathbf{x}),
\]
which retains the clean radial profile but allows the pairing amplitude to vary freely in the spatial directions. Projecting the pairing equation onto $y_0(u)$, we obtain
\begin{equation}
 \left[-\frac{G_0}{t r_{h0}^2}\nabla_{\mathbf{x}}^2+
 V_t(\mathbf{x})\right]\varphi=\epsilon(t)\varphi,
 \qquad
 V_t=\frac{\int_0^1du\,y_0^2 X_N^2(u,\mathbf{x};t)}{D},
 \label{eq:projected-random}
\end{equation}
where $t=T/T_{c0}$ and $G_0=D^{-1}\int_0^1du\,u^2y_0^2$. Each Fourier component of the normal-state neutral field $X_N$ is evaluated at $s=k/(r_{h0}\sqrt t)$.

Equation~\eqref{eq:projected-random} describes the competition between two effects. The gradient term penalizes spatial variations of the pairing amplitude, while the positive potential $V_t(\mathbf{x})$ suppresses pairing in regions of strong disorder. The lowest eigenmode can therefore reduce the effect of disorder by concentrating in regions where $V_t(\mathbf{x})$ is small.

The variational onset temperature $T_c^{\rm var}=t_{\rm var}T_{c0}$ is determined by
\[
 t_{\rm var}^2[\ell_0^2+\epsilon_{\min}(t_{\rm var})]=\ell_0^2.
\]
At a given temperature, the Rayleigh principle ensures that the lowest eigenvalue obtained from the restricted ansatz is an upper bound on the unrestricted lowest eigenvalue. Consequently, the first instability of the unrestricted system occurs at or above $T_c^{\rm var}$ during cooling. This provides a lower bound on the linear instability temperature for a finite sample with the same fixed boundary source.

For comparison with the weak-disorder calculation, we define the variational deficit and its leading approximation for an individual configuration,
\[
 \delta_{\rm var}=1-t_{\rm var},\qquad
 \delta^{(2)}=\frac{\langle V_1(\mathbf{x})\rangle}{2\ell_0^2},
\]
where $\langle\cdot\rangle$ denotes the spatial average. We also introduce the participation fraction
\[
 \mathcal P=\frac{\langle|\varphi|^2\rangle^2}{\langle|\varphi|^4\rangle}
\]
to quantify the spatial distribution of the pairing mode. A uniform mode has $\mathcal P=1$, while a mode concentrated in a small region of the sample has $\mathcal P\ll1$.

The Gaussian statistics of the impurity field provide an independent check of the leading-order calculation. Defining
\[
 w_{\mathbf{k}}=\frac{S_h^{\rm box}(k)\K(k/r_{h0})}{L^3},
\]
we obtain
\[
 \overline{\delta^{(2)}}=\sum_{\mathbf{k}}w_{\mathbf{k}},\qquad
 \operatorname{Var}(\delta^{(2)})=2\sum_{\mathbf{k}}w_{\mathbf{k}}^2.
\]
Both signs of each nonzero Fourier wavevector are included in the sums. The factor of two in the variance accounts for the equal Fourier powers at $\mathbf{k}$ and $-\mathbf{k}$ for a real impurity field. At fixed impurity spectrum and screening strength, the relative standard deviation of the leading-order deficit decreases as $L^{-3/2}$ in the large-volume limit.

For the numerical calculation, we choose $\xi_i r_{h0}=0.8$, $\Lambda_i/r_{h0}=3$, and $\hat g=0.1$. In units of $\tau=r_{h0}=1$, we consider two carrier densities, $n=10^3$ and $6.4\times10^4$, and two disorder amplitudes, $a=0.2$ and $0.7$. The amplitude $a$ is the ensemble root-mean-square value of the screened boundary source at the reference point $Lr_{h0}=20$ and $n=10^3$. For each amplitude, the input impurity power is kept fixed when changing the carrier density or system size. We use the same 32 Gaussian realizations across densities and amplitudes for each box size. The screening wave numbers $\kappa/r_{h0}\simeq1.03$ and $2.07$ bracket $1/(\xi_i r_{h0})=1.25$. The Gaussian factor thus varies appreciably over the relevant momenta. These samples probe spatial redistribution outside the broad, flat spectrum assumed in the short-screening power laws.

\begin{figure}[tbp]
 \centering
 \includegraphics[width=\linewidth]{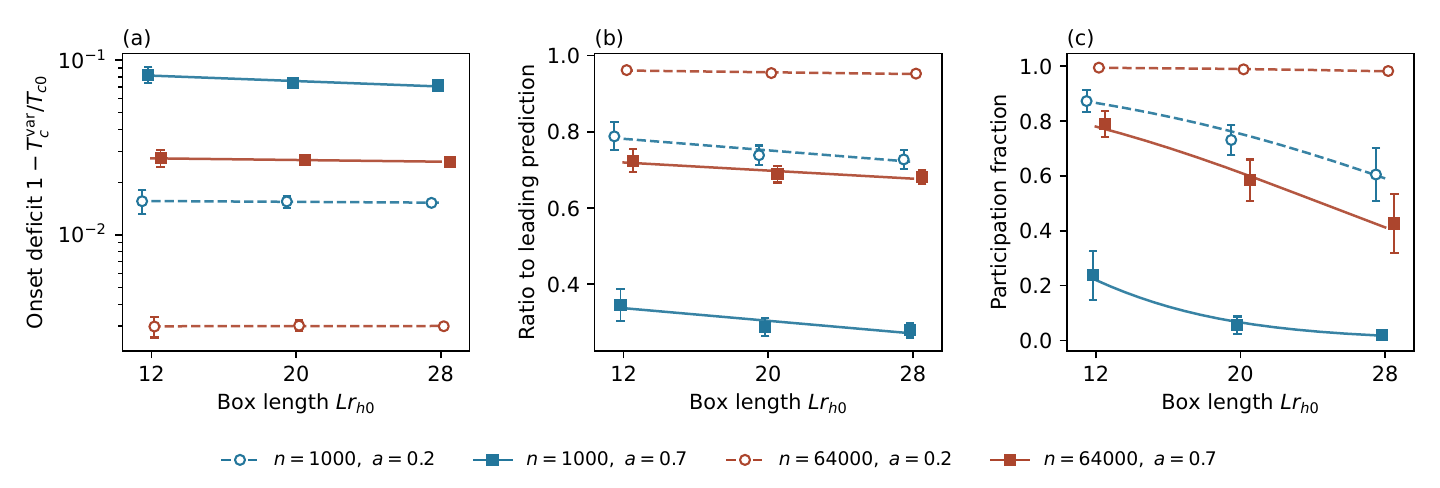}
 \caption{Three-dimensional Gaussian impurity ensemble in the clean radial-mode variational subspace. (a) Onset deficit $\delta_{\rm var}$. (b) Ratio $\delta_{\rm var}/\delta^{(2)}$ evaluated separately for each realization. (c) Participation fraction $\mathcal P$. Symbols give means over 32 realizations and bars show one sample standard deviation. Symbols and bars are offset horizontally for clarity. The lines are visual guides from unweighted linear fits in $Lr_{h0}$ to (a) $\ln\overline{\delta_{\rm var}}$, (b) $\overline{\delta_{\rm var}/\delta^{(2)}}$, and (c) $\ln[\overline{\mathcal P}/(1-\overline{\mathcal P})]$, transformed back to the plotted variables. Each fit uses three box sizes.}
 \label{fig:random-onset}
\end{figure}

Figure~\ref{fig:random-onset} reveals two distinct regimes. At higher carrier density and weaker disorder, the mean temperature deficit remains close to $0.0030$, and the mean ratio to the leading-order prediction lies between $0.95$ and $0.97$. The mean participation fraction exceeds $0.98$, indicating that the pairing mode remains nearly uniform.

At lower carrier density and stronger disorder, the pairing mode becomes strongly nonuniform. As the system size increases from $Lr_{h0}=12$ to $28$, the mean temperature deficit decreases from $0.0826$ to $0.0715$, while the mean of the samplewise ratios to the leading-order prediction decreases from $0.346$ to $0.280$. The mean participation fraction decreases from $0.237$ to $0.019$. These results show that the pairing mode can substantially reduce the effect of disorder by concentrating in favorable regions of the sample.

At the largest system size and the same input disorder amplitude, increasing the carrier density reduces the mean temperature deficit to $0.0262$ and increases the mean participation fraction to $0.427$. Stronger screening therefore reduces the suppression of the onset temperature and makes the pairing mode more spatially extended. For all sampled conditions, the numerical mean of the leading-order deficit agrees with the Gaussian statistical prediction within $1.1$ sampling standard errors.

The pairing mode can thus become strongly concentrated in space even when the onset temperature changes only moderately with system size. These results demonstrate spatial redistribution within the finite samples and the chosen variational subspace. Establishing a localization transition or global superconducting coherence in the thermodynamic limit would require further evidence.

\section{Finite periodic sources and the condensed branch}
\label{sec:finite-periodic}

The random-source calculation allows the mode to redistribute spatially while fixing its radial profile. We now prescribe a periodic neutral source along one boundary direction, $x$, and solve for the spatially varying pairing mode and its nonlinear continuation with unrestricted radial dependence. This deterministic benchmark isolates the response to a fixed source.

We return to $\Delta_\Psi=3$ and set $q_P=\eta=u_\Psi=1$. Introduce $\theta=r_{h0}x$ and the period average $\langle v\rangle_\theta=(2\pi)^{-1}\int_0^{2\pi}v\,d\theta$. The imposed boundary source is
\begin{equation}
\label{eq:periodic-source}
 \begin{aligned}
 h(\theta)&=\frac{a\,p(\theta)}{\sqrt{\langle p^2\rangle_\theta}},\\
 p(\theta)&=\cos\theta+0.50\cos(2\theta+0.73)+0.32\cos(3\theta-1.10).
 \end{aligned}
\end{equation}
The three harmonics provide several wavelengths and an asymmetric spatial distribution of the mass penalty. Their amplitudes and phases are chosen for this benchmark and have no material-specific calibration. Orthogonality gives $\langle p\rangle_\theta=0$ and $\langle p^2\rangle_\theta=(1+0.50^2+0.32^2)/2$. Thus $a=\sqrt{\langle h^2\rangle_\theta}$ is the root-mean-square source amplitude. Both $a$ and the physical period $2\pi/r_{h0}$ are fixed during cooling.

\subsection{Onset and redistribution of the pairing mode}
\label{sec:periodic-onset}

We now allow the fields to depend on both $u$ and $\theta$. We write $\Psi=u^3y$, $c=C_t/r_h^2$, and $w=u^4/f$. Since the physical period is fixed during cooling, the spatial gradient term acquires a factor $r_{h0}^2/r_h^2=t^{-1}$. Defining the differential operator
\[
 L_{P,Q}v=-\partial_u(P\partial_u v)-t^{-1}Q\partial_\theta^2v,
\]
we obtain the equations of motion from Eq.~\eqref{eq:pair} in a static real gauge,
\begin{equation}
\label{eq:periodic-field-equations}
 \begin{aligned}
 0&=L_{u^2f,u^2}y+(9u^5+X^2-wc^2)y+u^6y^3,\\
 0&=L_{1,1/f}c+2wy^2c,\\
 0&=L_{f/u^4,1/u^4}X+2y^2X.
 \end{aligned}
\end{equation}
The first equation describes the competition between the electric field, which favors condensation, and the neutral field, which suppresses it. It also includes the spatial gradient and nonlinear self-interaction of the pairing scalar. The remaining two equations describe how the electric and neutral fields respond to the condensate.

All fields are periodic in $\theta$. At the boundary $u=0$, we impose $X=h$, $c=\ell_0/t$, and a vanishing pairing source. At the horizon $u=1$, we impose $c=0$ and regularity of both scalar fields. The finite boundary value of $X$ modifies the effective mass of the pairing scalar, giving the local boundary exponents
\[
 \Delta_\pm(\theta)=\frac{5\pm\sqrt{1+4h(\theta)^2}}{2}.
\]
The source-free solution corresponds to the larger root. Spatial derivatives enter at higher radial order and may introduce logarithmic terms. The factor $u^3$ in our field redefinition therefore leaves room for a position-dependent exponent at finite disorder.

In the normal state, $y=0$ and $c_N=(\ell_0/t)(1-u)$. We obtain $X_N$ by propagating each harmonic of Eq.~\eqref{eq:periodic-source} into the bulk using Eq.~\eqref{eq:neutral-transfer}, with $s=m/\sqrt{t}$ for $m=1,2,3$. Linearizing the first equation in Eq.~\eqref{eq:periodic-field-equations} gives
\[
 [L_{u^2f,u^2}+9u^5+X_N^2]y=\lambda^2 W y.
\]
The onset temperature is determined by the lowest eigenvalue of this equation. Matching it to the physical electric driving term gives
\[
 t_c\lambda_{\min}(t_c,a)=\ell_0,\qquad t_c=T_c/T_{c0}.
\]
For small impurity amplitude $a$, the perturbative result derived in Sec.~\ref{sec:weak-disorder-kernel} applies. Averaging over one spatial period eliminates the cross terms between different harmonics, yielding
\begin{equation}
\label{eq:periodic-weak-shift}
 t_c=1-C_pa^2+O(a^4),\qquad
 C_p=\frac{\K(1)+0.50^2\K(2)+0.32^2\K(3)}{1+0.50^2+0.32^2}=0.491904.
\end{equation}
The corresponding kernel values are $\K(1)=0.51698$, $\K(2)=0.44300$, and $\K(3)=0.36643$. The independent two-dimensional calculation reproduces this perturbative result, as shown in Table~\ref{tab:mesh-convergence}.

\begin{table}[tbp]
 \centering
 \begin{tabular}{rrrr}
 \hline
 Radial $\times$ periodic cells & $\ell_0$ & $C_p$ & $T_c/T_{c0}$ at $a=0.80$\\
 \hline
 $48\times32$ & 9.76474 & 0.492690 & 0.875868\\
 $96\times64$ & 9.76622 & 0.492124 & 0.875754\\
 $144\times96$ & 9.76649 & 0.492008 & 0.875737\\
 \hline
 \end{tabular}
 \caption{Mesh convergence of the clean eigenvalue, weak periodic projection and finite-source onset. The independent radial calculation gives $\ell_0=9.76671$ and $C_p=0.491904$.}
 \label{tab:mesh-convergence}
\end{table}

At finite impurity amplitude, we use the Rayleigh principle to establish bounds on the onset temperature. Since the spatial-gradient and impurity-induced mass terms are nonnegative, the lowest eigenvalue satisfies $\lambda_{\min}^2\geq\ell_0^2$. Using the clean pairing mode $y_0(u)$ as a trial function also gives
\[
 \lambda_{\min}^2(t,a)\leq\ell_0^2[1+2a^2C_p(t)],
\]
where $C_p(t)$ is obtained from Eq.~\eqref{eq:periodic-weak-shift} by replacing $\K(m)$ with $\K(m/\sqrt t)$. The clean mode remains an admissible trial function in the finite-energy form domain despite the modified boundary exponent. In particular, the impurity contribution to the quadratic form is finite for bounded $X$.

Since $t_c\leq1$ and the pairing kernel decreases with momentum, we have $C_p(t_c)\leq C_p$. Combining these inequalities gives the nonperturbative bound
\begin{equation}
\label{eq:periodic-onset-bound}
 \frac{1}{\sqrt{1+2C_pa^2}}\leq\frac{T_c}{T_{c0}}\leq1.
\end{equation}

\begin{figure}[tbp]
 \centering
 \includegraphics[width=0.90\linewidth]{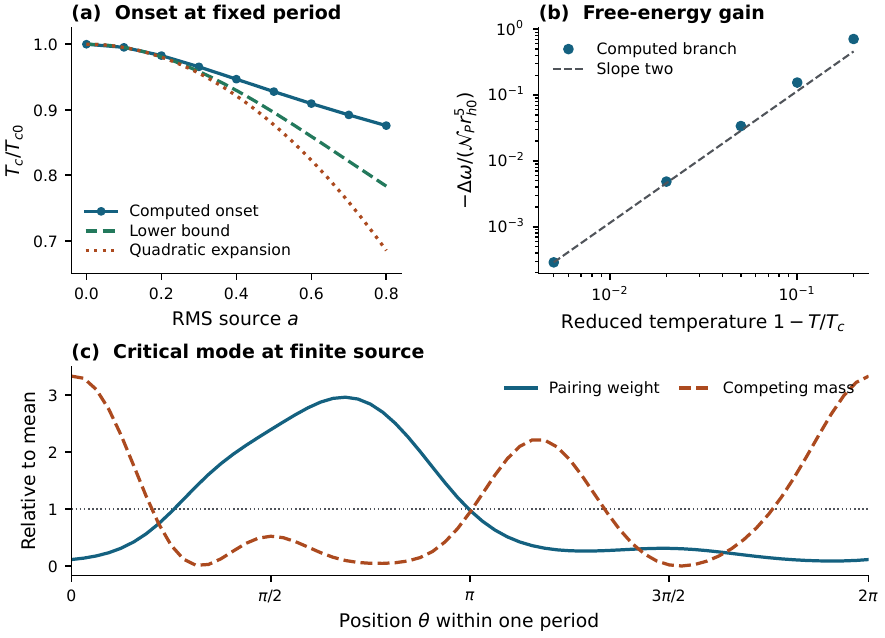}
 \caption{Finite periodic benchmark for Eq.~\eqref{eq:periodic-source}. (a) Numerical onset, quadratic approximation and variational lower bound. (b) Free-energy gain of the $a=0.80$ branch. The slope-two reference line is normalized at the point nearest the onset. (c) Pairing weight and competing mass at the same finite-source onset, each normalized by its period average. All panels use the $96\times64$ mesh.}
 \label{fig:periodic-benchmark}
\end{figure}

At $a=0.80$, the lower bound is $0.78335$, while extrapolating the quadratic approximation gives $T_c/T_{c0}=0.6852$, outside the allowed range. The full eigenvalue calculation gives $T_c/T_{c0}=0.87575$ on the $96\times64$ mesh, corresponding to a reduction of $12.4\%$. The quadratic extrapolation would give $31.5\%$. For $a=0.10$ and $0.40$, the numerical results are $0.99525$ and $0.94663$, respectively, as shown in Fig.~\ref{fig:periodic-benchmark}(a).

The weaker suppression at finite impurity amplitude can be understood from the spatial distribution of the critical pairing mode $y_c(u,\theta)$. Figure~\ref{fig:periodic-benchmark}(c) compares its spatial pairing weight,
\[
 P(\theta)=\int_0^1du\,W y_c^2,
\]
with the impurity-induced mass penalty evaluated using the clean radial profile at the same temperature,
\[
 M(\theta)=\int_0^1du\,y_0^2 X_N^2.
\]
Both quantities are normalized by their spatial averages. The pairing weight varies from $0.087$ to $2.96$ times its mean and has a correlation coefficient of $-0.574$ with the mass penalty. This negative correlation shows that the pairing mode concentrates preferentially in regions of weaker impurity suppression, while the spatial-gradient term limits this redistribution. The change in the radial penetration of the neutral field during cooling, through $s=m/\sqrt{t_c}$, also contributes to the deviation from the quadratic approximation.

\subsection{Free energy at matched sources}
\label{sec:periodic-free-energy}

The linear analysis determines when the normal state becomes unstable. To examine whether the resulting superconducting branch is thermodynamically favored, we solve the full nonlinear equations~\eqref{eq:periodic-field-equations} below the onset temperature and compare its free energy with that of the normal state at the same $T$, $\mu_P$, $n$, and $h$. We work in the canonical ensemble for the carrier charge and the grand canonical ensemble for the pairing charge. The contributions from the background geometry, the carrier-sector Legendre transform, and counterterms depending only on the fixed sources cancel in the free-energy difference.

Let $\delta c=c-c_N$ and $\delta X=X-X_N$ denote the changes in the electric and neutral fields due to condensation. We introduce the gradient quadratic form
\begin{equation}
\label{eq:gradient-norm}
 \|v\|_{P,Q}^2=\int_0^1du\,\left\langle P(\partial_u v)^2+t^{-1}Q(\partial_\theta v)^2\right\rangle_\theta.
\end{equation}
With the common regulator and fixed sources, the static pairing-sector functional in units of $\mathcal N_Pr_h^5$ is
\[
 \begin{aligned}
 \mathcal F={}&-\tfrac12\|c\|_{1,1/f}^2+\tfrac12\|X\|_{f/u^4,1/u^4}^2+\|y\|_{u^2f,u^2}^2\\
 &+\int_0^1du\,\left\langle (9u^5+X^2-wc^2)y^2+\tfrac12u^6y^4\right\rangle_\theta.
 \end{aligned}
\]
The negative sign of the electric contribution follows from working at fixed pairing chemical potential. Subtracting the normal-state functional and integrating by parts eliminates the cross terms involving $c_N$ and $X_N$, since these fields satisfy the normal-state equations and the boundary sources are unchanged. Multiplying the pairing equation by $y$ and integrating further simplifies the free-energy difference to
\begin{equation}
\label{eq:on-shell-free-energy}
 \frac{\Delta\omega}{\mathcal N_Pr_h^5}\equiv\frac{\omega_{\rm cond}-\omega_N}{\mathcal N_Pr_h^5}
 =\frac12\left[-\|\delta c\|_{1,1/f}^2+\|\delta X\|_{f/u^4,1/u^4}^2
 -\int_0^1du\,\langle u^6y^4\rangle_\theta\right].
\end{equation}
The electric and pairing-scalar contributions lower the free energy, whereas the neutral-field contribution raises it. The sign of $\Delta\omega$ therefore depends on their competition and must be determined from the nonlinear solutions.

\begin{table}[tbp]
 \centering
 \begin{tabular}{rrrr}
 \hline
 $T/T_c$ & $T/T_{c0}$ & $\langle|\Psi|\rangle_{\rm last}$ & $\Delta\omega/(\mathcal N_Pr_{h0}^5)$\\
 \hline
 0.995 & 0.87138 & 0.1260 & $-0.0002875$\\
 0.980 & 0.85824 & 0.2699 & $-0.004848$\\
 0.950 & 0.83197 & 0.4802 & $-0.03383$\\
 0.900 & 0.78818 & 0.7517 & $-0.15487$\\
 0.800 & 0.70060 & 1.1536 & $-0.71067$\\
 \hline
 \end{tabular}
 \caption{Nodeless condensed branch at $a=0.80$ on the $96\times64$ mesh. The scalar amplitude is averaged over the period in the radial cell nearest the horizon. The energy unit is fixed at $\mathcal N_Pr_{h0}^5$, introducing a factor $t^{5/2}$ relative to Eq.~\eqref{eq:on-shell-free-energy}.}
 \label{tab:condensed-branch}
\end{table}

Table~\ref{tab:condensed-branch} shows that $\Delta\omega<0$ at all five temperatures considered. The superconducting branch thus has a lower free energy than the normal state at these temperatures. Near the onset, a fourfold increase in $1-T/T_c$ increases the free-energy gain by a factor of $16.9$, close to the factor of $16$ expected from the mean-field behavior
\[
 -\Delta\omega\propto(1-T/T_c)^2.
\]
As shown in Fig.~\ref{fig:periodic-benchmark}(b), this behavior is consistent with a continuous transition from the normal state to the computed superconducting branch. Other branches with lower free energy may exist, including at higher temperatures.

Finally, because the finite impurity source modifies the boundary scaling dimension of the pairing scalar, we use the interior scalar amplitude reported in Table~\ref{tab:condensed-branch} to characterize the superconducting branch. Extracting a boundary condensate would require accounting for the position-dependent exponent.

\section{Discussion}
\label{sec:discussion}

Our results show that the density dependence of the superconducting onset is determined by both electrostatic screening and the pairing response. At long screening lengths, the $n^{-1/6}$ law is insensitive to the scaling dimension of the pairing operator. At shorter screening lengths, the density exponent depends on how the pairing mode responds to large-momentum perturbations, provided the impurity spectrum remains broad. Measuring this crossover may therefore provide information about the momentum-dependent pairing response. Our finite-disorder calculations also show that the pairing mode can reduce the effect of disorder by concentrating in regions of weaker impurity suppression. Neither the crossover nor the spatial redistribution can be predicted from the carrier susceptibility alone.

Applying our model to oxide superconductors requires independent information about the coupling between the screened impurity potential and the pairing field, the Coulomb interaction, and the impurity spectrum. In layered materials, the Coulomb interaction may differ from the three-dimensional form used here~\cite{Mauri}. Furthermore, when the same charge carriers are responsible for both screening and pairing, doping may change the clean transition temperature as well as the screening strength. Even within our two-sector model, a density-dependent impurity variance gives $T_{c0}-T_c\propto\Delta_i(n)n^{-1/6}$ in the long-screening regime, with all other parameters fixed. Experimental studies must therefore distinguish changes in screening from changes in intrinsic pairing and impurity concentration or strength.

The suppression of superconductivity by impurities need not be proportional to their contribution to electrical resistance. For example, increasing the ionic-radius mismatch at the Sr site in single-layer Bi2201 reduces $T_c$~\cite{Eisaki}, whereas electron irradiation of optimally Nb-doped SrTiO$_3$ nearly triples the residual resistivity with little change in $T_c$~\cite{LinIrradiation}. These observations suggest that the effect of impurities on pairing should be determined independently of their effect on transport. They motivate the introduction of an independent coupling $\gamma$ in our model but do not determine its numerical value.

Our finite-disorder results are limited to finite random samples within a restricted radial subspace and a periodic source with unrestricted radial dependence. Establishing the behavior of a bulk disordered superconductor requires calculations with unrestricted radial and spatial profiles over larger random samples. Moreover, the onset of scalar condensation identifies a pairing instability. Establishing global superconducting coherence requires further information, for example from the superfluid stiffness or transport properties. For comparison, Wang, Ge, and Ishigaki~\cite{WangGeIshigaki} studied the relation between $T_c$ and the zero-temperature superfluid stiffness obtained from optical conductivity in a Gubser--Rocha model. The density in our scaling laws refers to the normal charge carriers responsible for screening charged impurities.

\begin{acknowledgments}
W.-Y. W. is supported in part by the National Science and Technology Council of Taiwan under Grant Nos.~114-2112-M-033-011 and 115-2112-M-033-010.
\end{acknowledgments}

\section*{AI Use Disclosure}
OpenAI ChatGPT (6.3 Astra) assisted with manuscript editing, variational estimates, numerical implementation and checks, and figure preparation. The author directed the revision and takes responsibility for the content.

\section*{Data availability}
The numerical data underlying Figs.~\ref{fig:density-crossover}--\ref{fig:periodic-benchmark} and Tables~\ref{tab:static-screening}--\ref{tab:condensed-branch}, including radial profiles, results for individual impurity realizations, and mesh-refinement data, are available from the author upon reasonable request at \href{mailto:wenw@cycu.edu.tw}{wenw@cycu.edu.tw}.

\appendix
\section{Variational estimate for the static carrier response}
\label{app:static-response}

The uniform estimate in Sec.~\ref{sec:finite-momentum-bound} follows from a minimum principle for the static carrier fluctuation. For real functions $a$ with $a(0)=1$ and $a(1)=0$, consider
\begin{equation}
\label{eq:carrier-variational-functional}
 E_s[a]=\int_0^1\left[B_b^{3/2}(a')^2+s^2\frac{\sqrt{B_b}}{f}a^2\right]du,
 \qquad B_b=1+b^2u^6.
\end{equation}
Its unique minimizer is the solution $a_s$ of Eq.~\eqref{eq:finite-momentum-susceptibility}. Integrating by parts and using that equation yields $E_s[a_s]=-a_s'(0)=\chi_n(k)/(\tau r_h)$. Positivity of the momentum term gives $E_s[a_s]\geq E_0[a_0]$. In the opposite direction, the variational principle gives $E_s[a_s]\leq E_s[a_0]=E_0[a_0]+s^2J(b)$. With $s=k/r_h$ and $r_h=r_{h0}$ these inequalities prove Eq.~\eqref{eq:static-response-bound}.

At zero momentum the conserved radial flux gives the explicit unit-source solution
\begin{equation}
\label{eq:zero-momentum-carrier-mode}
 a_0(u)=\frac{\int_u^1(1+b^2v^6)^{-3/2}\,dv}{\int_0^1(1+b^2v^6)^{-3/2}\,dv}.
\end{equation}
It vanishes linearly at the horizon, so the apparent singularity from $1/f$ in $J(b)$ is integrable.

To obtain the large-density behavior of the bound, put $m=b^{1/3}=r_*/r_h$, $x=mu$ and $L(x)=\int_x^\infty(1+v^6)^{-3/2}dv$. Then $a_0=[L(x)-L(m)]/[L(0)-L(m)]$. In the limit $m\gg1$,
\begin{equation}
\label{eq:variational-high-density}
 J(b)=\frac{J_\infty+o(1)}{m},\qquad
 J_\infty=\int_0^\infty\sqrt{1+x^6}\left[\frac{L(x)}{L(0)}\right]^2dx
 =0.31875694\ldots .
\end{equation}
The limiting integral converges since $L(x)\sim x^{-8}/8$ and its integrand decays as $x^{-13}$. For $x\leq m/2$, the blackening denominator is bounded away from zero, so the convergent limit can be taken there. For $m/2<x<m$, the difference $L(x)-L(m)=O[(m-x)m^{-9}]$ cancels the horizon singularity. This region contributes only $O(m^{-12})$ to $mJ(b)$. Substitution into $\varepsilon=\hat gJ(b_0)$ yields the high-density estimate in Eq.~\eqref{eq:tf-error-bound}.

\section{Dependence on the ultraviolet pairing dimension}
\label{app:general-dimension}

For $m_\Psi^2=\Delta(\Delta-5)$ and $\Delta>5/2$, factor the normalizable clean solution as $\Psi_0=u^\Delta y_\Delta$ and keep the neutral scalar massless. The generalization of Eq.~\eqref{eq:clean-pairing-mode} is
\begin{equation}
\label{eq:general-clean-mode}
 -(u^{2\Delta-4}f y_\Delta')'+\Delta^2u^{2\Delta-1}y_\Delta
 =\ell_0^2 W_\Delta y_\Delta,\qquad
 W_\Delta=\frac{u^{2\Delta-2}(1-u)^2}{f}.
\end{equation}
We normalize the regular boundary solution by $y_\Delta(0)=1$. Horizon regularity gives $5y_\Delta'(1)=-\Delta^2y_\Delta(1)$. Defining $D_\Delta=\int_0^1 W_\Delta y_\Delta^2du$, the projected kernel is $\K_\Delta=N_\Delta/(2\ell_0^2D_\Delta)$, with
\begin{equation}
\label{eq:general-overlap}
 \begin{aligned}
 N_\Delta(s)&=\int_0^1u^{2\Delta-6}y_\Delta^2X_s^2\,du\\
 &\sim s^{-\alpha}\int_0^\infty x^{\alpha-1}(1+x+x^2/3)^2e^{-2x}\,dx,
 \qquad \alpha=2\Delta-5.
 \end{aligned}
\end{equation}
The extra radial weight comes from the scalar mass perturbation in the generalized Sturm--Liouville equation. The asymptote follows by setting $x=su$ and using the boundary normalization of $y_\Delta$.

For $0<\alpha<3$, rescaling $k=\kappa x$ in the continuum integral gives a finite coefficient proportional to
$\int_0^\infty x^{2-\alpha}(1+x^2)^{-2}dx=\tfrac12\Gamma[(3-\alpha)/2]\Gamma[(1+\alpha)/2]$. Thus, in the density-dominated short-screening regime,
\begin{equation}
\label{eq:general-density-exponent}
 I_{\rm TF}\propto\kappa^{-(1+\alpha)},\qquad
 T_{c0}-T_c\propto n^{-(\Delta-2)/3},\qquad 5/2<\Delta<4.
\end{equation}
At $\alpha=3$, the intermediate momentum range gives a factor of $\ln(\kappa/r_{h0})$ multiplying $\kappa^{-4}$. For $\alpha>3$, the integral of $k^2R_\Delta(k/r_{h0})$ converges, and the leading behavior is $\kappa^{-4}$. These continuum results assume the relevant impurity spectrum extends to sufficiently high momentum. For a fixed finite cutoff $\Lambda_i\ll\kappa$, the same $\kappa^{-4}$ power follows directly by expanding the denominator uniformly over the support of the spectrum. The long-screening exponent is unchanged for a flat low-momentum spectrum as long as the zero-momentum overlap is finite and nonzero.

\section{Numerical methods and convergence}\label{app:numerics}
OpenAI ChatGPT (6.3 Astra) assisted with the variational estimates, numerical implementation, convergence checks, and figure preparation. We describe the numerical tests used to assess the results below.

\paragraph{Radial solutions and momentum integration.}
We solve the radial boundary-value problems by adaptive collocation. For $\Delta=3$ an independent derivative of the clean onset with respect to a uniform mass shift gives $-\partial\ln T_c/\partial m_\Psi^2=0.549911$ at $m_\Psi^2=-6$, in agreement with $\K(0)$. For Fig.~\ref{fig:pairing-dimension} we integrate the neutral equation in $\ln u$ and evaluate the momentum integral up to $s_{\max}=32768$. Monotonicity gives an upper bound $R_\Delta(s_{\max})/(2\pi^2s_{\max})$ on the omitted contribution to $r_{h0}I_{{\rm TF},\Delta}$. At $q=512$ this bound is below $4.9\times10^{-4}$ of the computed integral for $\Delta=3$ and $5.0\times10^{-6}$ for $\Delta=7/2$. Doubling the logarithmic momentum sampling and refining the radial grid leave both exponents unchanged to the precision quoted in Sec.~\ref{sec:pairing-dimension}.

For Table~\ref{tab:static-screening}, we interpolate the logarithms of the refined overlap and susceptibility against log momentum using cubic splines. The integral is evaluated by Gauss--Legendre quadrature in log momentum. For $s>s_{\max}$ we add the leading $\Delta=3$ asymptotic tail $R(s_{\max})/(4\pi^2s_{\max})$ to both dimensionless integrals. The susceptibility grid spans $0.002\leq k/r_{h0}\leq1400$, with the thermodynamic and large-$k$ limits outside this interval. Increasing the number of susceptibility samples from 101 to 201 changes $I_{\rm full}/I_{\rm TF}$ by less than $10^{-7}$ in all four cases.

\paragraph{Random sources.}
For $Lr_{h0}=12,20,28$, we use Fourier grids of $14^3,24^3,33^3$ points, respectively, with 24 radial Gauss--Legendre nodes. We sample real unit-variance Gaussian noise on each grid and filter its Fourier transform by the square root of the source spectrum. To fix the amplitude $a$, we write $S_h^{\rm box}(k)=A F_n(k)$, where $F_n$ contains the Gaussian cutoff and the squared inverse screening denominator. In the numerical units of Sec.~\ref{sec:random-onset}, the common normalization is
\[
 A=\frac{a^2 L_{\rm ref}^3}{\sum_{\mathbf{k}} F_{n_{\rm ref}}(k)},\qquad
 L_{\rm ref}=20,\qquad n_{\rm ref}=10^3.
\]
The sum uses the reference box. This normalization preserves fluctuations in the spatial mean square of $h$ from sample to sample. We interpolate $X_s$ on a grid with spacing $0.05$ in $s$ and evaluate $V_t$ by inverse Fourier transformation at each radial node before squaring and integrating.

We solve the lowest spatial eigenvalue problem iteratively and locate the root of the onset equation in Sec.~\ref{sec:random-onset}. For the first three realizations at each of the twelve combinations of box size, density, and amplitude, we increased the grid by eight points per direction and used 40 radial nodes, holding the Fourier coefficients of the physical source fixed. The maximum absolute changes in $\delta_{\rm var}$, $\delta_{\rm var}/\delta^{(2)}$, and $\mathcal P$ were below $1.8\times10^{-5}$, $6.8\times10^{-5}$, and $3.9\times10^{-4}$, respectively. These are resolution checks for the sampled configurations within the restricted radial subspace.

\paragraph{Periodic source.}
We use radial cell centers, face fluxes, and periodic finite differences in $\theta$. A sparse generalized eigenvalue problem gives the onset on each mesh, normalized to that mesh's own clean eigenvalue. We solve the nonlinear equations by Newton iteration, initialized near the lowest mode. On the $96\times64$ mesh, the direct subtracted functional and Eq.~\eqref{eq:on-shell-free-energy} agree to within $4\times10^{-14}$ in the units of Table~\ref{tab:condensed-branch}. At the five fixed ratios $T/T_c$ in that table, changing to $144\times96$ cells shifts the free-energy differences by less than $0.05\%$ relative to the $96\times64$ values.

\end{document}